\documentclass[aps,floatfix,twocolumn,prl,nofootinbib,superscriptaddress,longbibliography]{revtex4-2}
\usepackage{array}
\usepackage{amsmath,amsfonts,amssymb,stackrel}
\usepackage{hyperref}
\hypersetup{colorlinks=true}
\hypersetup{urlcolor=blue}
\hypersetup{citecolor=black}
\hypersetup{menucolor=black}
\hypersetup{linkcolor=black}
\usepackage{cleveref}
\usepackage{cancel,makecell}
\usepackage[T1]{fontenc}
\usepackage[utf8]{inputenc}
\usepackage{tikz}
\usepackage{cancel}
\usepackage[normalem]{ulem}
\newcommand{\Eb}{\overline{E}}
\newcommand{\grp}{\textbf{p}}

\newcommand{\be}{\begin{equation}}
\newcommand{\ee}{\end{equation}}
\newcommand{\bea}{\begin{eqnarray}}
\newcommand{\eea}{\end{eqnarray}}

\newcommand{\meanv}[1]{\langle #1 \rangle}

\newcommand{\meanvlr}[1]{\left\langle #1 \right\rangle}

\newcommand{\bb}[1]{\left( #1 \right)}

\newcommand{\bbcro}[1]{\left[ #1 \right]}

\newcommand{\ii}{\textrm{i}}
\newcommand{\dd}{\textrm{d}}
\newcommand{\eee}{\textrm{e}}
\newcommand{\rr}{\textbf{r}}
\newcommand{\RR}{\textbf{R}}
\newcommand{\PP}{\textbf{P}}

\newcommand{\qq}{\textbf{q}}

\newcommand{\vv}{\textbf{v}}

\newcommand{\pp}{\textbf{p}}

\def\bleu{\color{blue}}

\newcommand{\kF}{k_{\rm F}}

\newcommand{\TF}{T_{\rm F}}

\newcommand{\pF}{p_{\rm F}}
\newcommand{\vF}{v_{\rm F}}
\newcommand{\EF}{\epsilon_{\rm F}}

\newcommand{\upa}{\uparrow}
\newcommand{\dwa}{\downarrow}

\newcommand{\eqqref}[1]{Eq.~\eqref{#1}}
\newcommand{\eqqrefs}[2]{Eqs.~\eqref{#1}--\eqref{#2}}

\usepackage{tikz}
\usetikzlibrary{shapes.geometric, positioning, shadings, arrows.meta}
\usetikzlibrary{calc,patterns,decorations.pathmorphing,decorations.markings}

\tikzset{->-/.style={decoration={
  markings,
  mark=at position .5 with {\arrow{>}}},postaction={decorate}}}
\tikzset{-<-/.style={decoration={
  markings,
  mark=at position .5 with {\arrow{<}}},postaction={decorate}}}
\tikzset{phantom->-/.style={decoration={
  markings,
  mark=at position .5 with {\arrow[scale=2]{>}}},postaction={decorate}}}

\tikzset
  {
    ,my bubble/.style = 
      {
        ,draw=#1!70
        ,fill=#1!10
        ,ellipse
        ,inner sep=1pt
        ,minimum width=2em
        ,minimum height=2em
        ,align=center
      }
    ,my end/.style =
      {
        ,draw=#1!70
        ,top color=#1!10
        ,bottom color=#1!50
        ,minimum height=6em
        ,text width=6em
        ,inner sep=0pt
        ,align=center
      }
    ,my arrow/.style =
      {
        ,>=Stealth
        ,->
        ,draw=black
      }
  }
  
\tikzset{serpent/.style={decoration={snake},postaction={decorate}}}

\PassOptionsToPackage{hyphens}{url}

\let\oldsout\sout
\let\oldcite\cite

\renewcommand{\sout}[1]{%
  \begingroup
  \renewcommand{\cite}[1]{\mbox{\oldcite{##1}}}%
  \oldsout{#1}%
  \endgroup
}

\begin{document}

\title{Two-fluid hydrodynamics with fermionic quasiparticles in a superfluid Fermi gas}

\newcommand{\pilou}[1]{{\red #1}}
\newcommand{\hk}[1]{{\bleu #1}}
\newcommand{\hkrm}[1]{{\color{red} \sout{ #1}}}

\author{Pierre-Louis Taillat}
\affiliation{Laboratoire de Physique Théorique de la Matière Condensée,
Sorbonne Université, CNRS, 75005, Paris, France}
\author{Hadrien Kurkjian}
\email{hadrien.kurkjian@cnrs.fr}
\affiliation{Laboratoire de Physique Théorique de la Matière Condensée,
Sorbonne Université, CNRS, 75005, Paris, France}

\begin{abstract}
We derive the transport coefficients of two-fluid hydrodynamics in a superfluid Fermi gas
including second-order effects in the scattering length $a$.
We first dress the fermionic atoms into Landau quasiparticles,
which renormalizes their mass and interactions.
In the superfluid phase, the Landau quasiparticles turn
into Bogoliubov quasiparticles (bogolons) which form the
dominant contribution to the normal fluid in the Bardeen-Cooper-Schrieffer (BCS)
regime. In the hydrodynamic limit, the superfluid in local equilibrium is entirely 
described by its phase $\theta$
and the relaxation arises through collisions among bogolons.
The non-conservation of the bogolon number gives rise to a phase viscosity
$\zeta_{\rm s}$ (or $\zeta_3$), which relaxes the gradients of the superfluid counterflow.
Treating the collision integral without a relaxation-time approximation, we derive systematic expressions for $\zeta_{\rm s}$
(along with the shear viscosity $\eta$ and thermal conductivity $\kappa$, already present in the normal phase)
as functions of temperature.
Near $T_{\rm c}$, $\zeta_{\rm s}$ diverges as $1/\sqrt{T_{\rm c}-T}$
revealing the progressive restoration of the quasiparticle-number conservation,
while $\eta$ and $\kappa$ exhibit cusps. These behaviors are observable
in the attenuation of second sound, and can serve as a points of comparison
for measurements performed at unitarity. 

\end{abstract}
\maketitle

\section{Introduction}
A distinctive feature of quantum matter is its ability to form macroscopically coherent condensed phases. This collective order is characterized by gauge fields, whose variations describe distortions of the macroscopic wavefunction \cite{Martin1965}. The most common example is Bose-Einstein condensation, where the gauge field originates from the $\mathrm{U(1)}$ symmetry and is identified with the condensate phase $\theta$.

The fluid is then no longer described by classical Navier-Stokes equations as in the normal phase \cite{LandauLifshitzVol9,BaymPethick,devvisco}, but by a two-fluid model  with interpenetrating fluids \cite{Tisza1938,Landau1941,Martin1965}. The superfluid is entirely described by $\theta$ and generates no dissipation, while the normal fluid consists of excitations above the condensate \cite{Khalatnikov1966,Khalatnikov}, whose number is not conserved. The coupling between the superfluid and normal components opens new dissipation channels, in particular a phase viscosity $\zeta_{\rm s}$ (also denoted by $\zeta_3$), which allows for the diffusive relaxation of the condensate phase \cite{brouillther} while still allowing persistent supercurrents.

The two-fluid model supports an additional collective mode, known as second sound \cite{Heiselberg2006,Pitaevski2015,Liu2018hydro,Liu2022}, which describes the propagation of an entropy wave, in contrast to ordinary sound (first sound), which is a wave of the total density. The velocity of second sound is related to the phase stiffness $\rho_{\rm s}$, and its attenuation to $\zeta_{\rm s}$ as well as to the transport coefficients of the normal phase, namely the shear viscosity $\eta$ and the thermal conductivity $\kappa$ \cite{Wolfle1990}. Second sound has been observed in helium-4 \cite{Fairbank1947,Herlin1949,MAMALADZE1966,Ahlers1993,Ahlers1983} and, more recently, in ultracold Bose \cite{Hadzibabic2021,Hadzibabic2022} and Fermi \cite{Stringari2013,HeckerDenschlag2021,Pan2022,Zwierlein2024} gases.

When the fluid consists of fermionic particles, such as helium-3 atoms, ultracold fermionic atoms, or neutrons \cite{Pethick2013,Urban2016,Clark2019}, macroscopic coherence is established between Cooper pairs. Close to the critical temperature $T_{\rm c}$ and in the BCS regime (i.e., when the pairs are weakly bound), the normal fluid is itself fermionic: it is described in terms of gapped pair-breaking excitations, the Bogoliubov quasiparticles. Thermalization occurs through collisions among these fermionic quasiparticles \cite{Stephen1965,Nozieres1969,Shumeiko1973,Einzel1978,Nagai1979,Galaiko1975,Reichl1980-1}, much in the same way as a Fermi liquid thermalizes through collisions among Landau quasiparticles. This situation differs markedly from that of Bose condensates \cite{Martin1965} (or even Fermi condensates in the regime $T \ll T_{\rm c}$ \cite{Schafer2007,Manuel2009,annalen}), where the normal fluid consists predominantly of phonons. The isolated Fermi fluid considered here also differs from electron fluids, which exchange energy and momentum with the crystal lattice and impurities, and are subject to long-range interactions \cite{Eliashberg1972,Gurevich1974,Goldman1976,Volkov1975}.

In this fermionic regime, few ab initio approaches \cite{Bhattacharyya1976,Bhattacharyya1977,Smith1977,Smith2005b} have succeeded in quantitatively predicting the transport coefficients from microscopic properties, even for simple models such as gases with contact interactions \cite{Shumeiko1973,Reichl1980-1}. This is due to the complexity of the relaxation mechanisms, which involve $1\leftrightarrow3$ processes associated with the breaking and formation of pairs, in addition to the elastic $2\leftrightarrow2$ processes of the normal phase. The most developed approach is that of Einzel, Vollhardt, and W{\"o}lfle \cite{Einzel1978,Wolfle1978,Wolfle1977,Einzel1984,Wolfle1990}, whose predictions have been compared with measurements of the transport coefficients of helium-3 \cite{Carless1983}. Their treatment of the collision integral nevertheless relies on a variational approximation which is uncontrolled away from asymptotic temperature regimes.

In this Letter, we present a microscopic approach to two-fluid hydrodynamics in a Fermi gas with contact interactions in the BCS regime ($\kF a<0$, with $\kF$ the Fermi wavevector 
and $a$ the scattering length). We use a low-energy effective theory \cite{VolumeI,VolumeII} that reduces to Fermi-liquid theory for $T>T_{\rm c}$ and incorporates 
the Gor'kov and Melik-Barkhudarov (GMB) corrections \cite{GMB,Moritz2022} to the order parameter $\Delta$.
We solve the collision integral without resorting to a variational approximation, thereby obtaining controlled expressions for $\zeta_{\rm s}$, $\eta$, and $\kappa$ 
including second-order interaction effects in $\kF a$ (to Lee-Huang-Yang order). 
The bulk viscosity $\zeta_2$ and the cross bulk-phase viscosity $\zeta_1$ 
are both negligible in the BCS regime (and vanish at unitarity by 
conformal invariance \cite{Son2007}). As a function of $T/T_{\rm c}$, we observe 
cusps in both $\eta$ and $\kappa$ \cite{Bhattacharyya1976,Smith2005b} and, most importantly, a divergence 
$\propto(T_{\rm c}-T)^{-1/2}$ in $\zeta_{\rm s}$ 
as the quasiparticle-number relaxation slows down \cite{Shumeiko1973,Wolfle1990}.

Combining our results, we predict the second-sound attenuation, which has recently been measured at unitarity \cite{Pan2022,Zwierlein2024}. 
Our controlled weak-coupling approach provides a reference for understanding how dissipative mechanisms evolve towards the strongly-correlated regime, 
where the normal fluid no longer obeys a kinetic equation.

\textit{Nambu kinetic equation and Bogoliubov rotation}---
We consider a gas of spin-1/2 fermions with mass $m$
confined to a cubic volume $V$ with equilibrium total density $\rho = p_{\rm F}^3/3\pi^2$ ($\pF$ is the Fermi momentum). 
The particles interact through contact
interactions characterized by the $s$-wave scattering length $a$.
On the BCS side of the BEC-BCS crossover ($\kF a$ small and negative)
and at low temperatures ($T\ll \TF$, with $\TF$ the Fermi temperature),
the gas behaves effectively as a Fermi liquid of Landau quasiparticles,
whose dynamics is described by
the effective Hamiltonian
\begin{multline}\label{eq:H}
\hat H_{\rm eff}=E_0+\sum_{\pp\sigma} \epsilon_{\pp} \hat{\gamma}_{\pp\sigma}^\dagger \hat{\gamma}_{\pp\sigma}+\frac{1}{2{V}}\sum_{\substack{\pp_1\pp_2\pp_3\pp_4\\\sigma,\sigma'}}{\delta_{\pp_1+\pp_2}^{\pp_3+\pp_4}}\\ \times\mathcal{B}_{\sigma\sigma'}(\pp_1,\pp_2|\pp_3,\pp_4)\delta(\hat{\gamma}_{\pp_1\sigma}^\dagger \hat{\gamma}_{\pp_4\sigma}) \delta(\hat{\gamma}_{\pp_2\sigma'}^\dagger \hat{\gamma}_{\pp_3\sigma'})
\end{multline}
where $\hat{\gamma}_{\pp\sigma}$ annihilates a quasiparticle of momentum $\pp$ and spin $\sigma$.
The amplitude $\mathcal{B}$ encompasses the Landau interaction function
$f_{\sigma\sigma'}$ for $\pp_1=\pp_4$, the pairing interaction $g_{\sigma\sigma'}$  for $\pp_1=-\pp_2$,
and the collision amplitude $\mathcal{A}_{\sigma\sigma'}$ for generic noncollinear
wavevectors \cite{VolumeI}.

Below $T_c$, the Landau quasiparticles form a condensate of Cooper pairs.
To treat the U(1) symmetry of the equilibrium condensed state,
we perform a gauge transformation of the Nambu spinor in real space
\cite{Nozieres1969,Wolfle1990,Wolfle1978,Einzel1978,Reichl1980-1}:
\begin{equation}\label{eq:jauge}
    \hat{\Gamma}(\textbf{r},t) = 
    \begin{pmatrix}
        \hat{\gamma}_{\uparrow}(\textbf{r},t) \\ \hat{\gamma}_{\downarrow}^{\dagger}(\textbf{r},t)
    \end{pmatrix} 
    = \textrm{exp}\left({\ii\frac{\hat{\theta}(\textbf{r},t)}{2}\sigma_z} \right)\hat{\Gamma}^{\rm g}(\textbf{r},t)
\end{equation}
where $\hat{\gamma}_{\sigma}(\textbf{r},t)=(1/\sqrt{V})\sum_{\textbf{p}}\textrm{e}^{\ii\textbf{p}\cdot\textbf{r}}\hat{\gamma}_{\textbf{p}\sigma}$ 
is the Fourier transform of $\hat{\gamma}_{\pp\sigma}$, the $\sigma_i$ are the Pauli matrices, $\hat\theta(\rr,t)$ is the condensate phase operator, and the superscript ``${\rm g}$'' indicates gauge-invariant variables.

The gauge-invariant equilibrium state is the superposition of the fixed-phase symmetry-breaking
BCS states; it has a real pairing gap $\Delta\propto\meanv{\hat \gamma_{\downarrow}^{\rm g} \gamma_{\uparrow}^{\rm g}}_{\rm eq}\in\mathbb{R}$.
In an out-of-equilibrium state, the variation of $\theta$ describes the condensate dynamics
through an instantaneous chemical potential $-\partial_t \hat{{\theta}}/2$
and a superfluid velocity $\hat\vv_{\rm s}=\nabla_{\rr}\hat{\theta}/2m$. The gauge transformation
\eqqref{eq:jauge} amounts to working in the rest frame of the condensate, moving
at a velocity $\vv_{\rm s}$ with respect to the laboratory frame.

In the moving frame, the Hamiltonian is Doppler shifted
by $\hat \PP\cdot\vv_s(\hat \RR)$, which becomes in second
quantization:
\be \label{eq:Doppler}
\hat{H}= \hat{H}^{\rm g}_{\rm eff}-\ii\int\dd^3 \rr(\hat{\Gamma}^{\rm g}(\rr))^\dagger\frac{\hat\vv_{\rm s}\cdot \nabla_{\rr}+\nabla_{\rr}\cdot \hat\vv_{\rm s}}{2}\hat{\Gamma}^{\rm g}(\rr)
\ee
\begin{equation}\label{eq:derivee_jauge}
    \ii\partial_t \hat{\Gamma}^{\rm g} \!=\! \left[\hat{\Gamma}^{\rm g},\hat{H}\right] + \color{black} \frac{\partial_t \hat{\theta}(\textbf{r},t)}{2}\sigma_z \hat{\Gamma}^{\rm g}
\end{equation}
where $\hat{H}^{\rm g}_{\rm eff}$ is the gauge invariant Hamiltonian (obtained by replacing $\hat\gamma$ with $\hat\gamma^{\rm g}$ in \eqqref{eq:H}). 
The Doppler shift proportional to $\vv_{\rm s}$ in \eqqref{eq:Doppler}
stems from both the quadratic and quartic terms of $\hat H_{\rm eff}$ and
enforces the invariance under the Galilean boost $\hat \PP\to \hat \PP+m\hat \vv_s$, with the bare particle mass $m$.

We introduce the Bogoliubov quasiparticles, whose spinor $\hat{{B}}$
is related to $\hat{\Gamma}^{\rm g}$ by a unitary transformation in momentum space:
\begin{equation}\label{eq:Bogoliubov}
    \hat{B}_{\textbf{p}} =  
    \begin{pmatrix}
        \hat{b}_{\pp\uparrow} \\ \hat{b}_{-\pp\downarrow}^{\dagger}
    \end{pmatrix}  =
    \mathcal{U}_{\textbf{p}} \hat{\Gamma}^{\rm g}_{\textbf{p}}, \text{ with } \mathcal{U}_{\textbf{p}}=\begin{pmatrix} U_\pp & V_\pp\\-V_\pp & U_\pp\end{pmatrix}
\end{equation}
The Bogoliubov amplitudes $U_\pp=\sqrt{(1+{\xi_\pp}/{E_\pp})/2}$ and $V_\pp=\sqrt{(1-{\xi_\pp}/{E_\pp})/2}$
are chosen to diagonalize the Nambu energy matrix:
\begin{equation}\label{eq:Bogoliubov_energy}
    \mathcal{U}_{\textbf{p}}\left[\xi_\pp\sigma_z +\Delta\sigma_x\right]\mathcal{U}_{\textbf{p}}^{\dagger} = E_{\textbf{p}}\sigma_z
\end{equation}
where $\xi_\pp=\epsilon_\pp-\mu$ and $E_\pp=\sqrt{\xi_\pp^2+\Delta^2}$ are the eigenenergies of the Landau and Bogoliubov quasiparticles respectively
and $\Delta$ solves the equilibrium gap equation
\begin{equation}\label{eq:gap_equation}
    \Delta = - \frac{g^s_{\upa\dwa}}{V}\sum_{\substack{\textbf{p}\\|p-\pF|<\Lambda/{2}\vF}}\frac{\Delta}{2E_{\textbf{p}}}(1-2n_{\rm eq}(E_\pp))
\end{equation}
Unlike in standard BCS approaches, our $s$-wave pair interaction $g^s_{\upa\dwa}$ does not
coincide with the bare coupling constant. It incorporates head-on processes in all possible directions 
$g^s_{\upa\dwa}=\int (\dd\Omega_{\pp'}/4\pi)\mathcal{B}_{\upa\dwa}(\pp,-\pp|-\pp',\pp')$ and retains
a logarithmic dependence on the cutoff $\Lambda$
\cite{VolumeI}: $1/G^s_{\upa\dwa}=1/g^s_{\upa\dwa}+N_0\text{ln}({2}\Lambda/\vF\pF)$ where
$G^s_{\upa\dwa}$ is the renormalized $s$-wave pairing interaction and $N_0=m^\ast \pF/2\pi^2$ is the density of states at the Fermi level.
Compensating this infrared divergence with the UV divergence in \eqqref{eq:gap_equation},
we have $\Delta/\EF=\eee^{1/N_0 G^s_{\upa\dwa}}$.
Our expression of $G^s_{\upa\dwa}$ to second order in $\kF a$ \cite{VolumeII}
contains the GMB preexponential correction \cite{GMB}
to the BCS expression of $\Delta$.

We now consider a slowly varying perturbation of the fluid
with wavenumber $\qq$, $q\ll\pF$, and a typical frequency $\omega\ll\mu$.
The weakly-correlated dynamics of the Bogoliubov
quasiparticles (the ``bogolons'') is fully described by the Nambu
distribution function
\begin{equation}\label{eq:density_matrix}
N(\textbf{p},\textbf{q})  = \meanv{\hat{B}_{\textbf{p}+\textbf{q}/2}\hat{B}^{\dagger}_{\textbf{p}-\textbf{q}/2}  }
\end{equation}
The diagonal of this matrix distribution describes the density of bogolons, hence the normal fluid, while the off-diagonal elements describes the
distortion of the Cooper pair wavefunction (excluding its phase that we have
extracted via the gauge transformation).

One derives the kinetic equation for $N$ following the usual procedure of Markovian elimination of
the quartic correlation functions \cite{Nozieres1969,Galaiko1975,VolumeI,theserepplinger}:
\begin{widetext}
\begin{equation}\label{eq:matrix_kinetic}
    \ii\partial_t N(\textbf{p},\textbf{q}) = E_{\textbf{p}_+}\sigma_zN(\textbf{p},\textbf{q})-N(\textbf{p},\textbf{q})\sigma_zE_{\textbf{p}_-} +\delta \mathcal{E}(\textbf{p},\textbf{q})N_{\rm eq}(E_{\textbf{p}_-})-N_{\rm eq}(E_{\textbf{p}_+})\delta \mathcal{E}(\textbf{p},\textbf{q}) +\ii I_\pp[N]
\end{equation}
\begin{equation}\label{energy_matrix}
     \delta \mathcal{E}(\pp)=\mathcal{U}_{\pp_+}     \delta E({\textbf{p}})  \mathcal{U}_{\pp_-}^\dagger \quad \text{with} \quad \delta E({\textbf{p}},\qq) = \begin{pmatrix}
        \delta \epsilon_{\textbf{p}\uparrow} +\frac{\Dot{\theta}(\qq)}{2}+\mu+\textbf{p}\cdot \vv_{\rm s}(\qq) & \delta\Delta(\qq) \\ \delta \Delta^{*}(-\qq) &  -\left(\delta \epsilon_{-\textbf{p}\downarrow}+\frac{\Dot{\theta}(\qq)}{2}+\mu\right)+\textbf{p}\cdot\vv_{\rm s}(\qq)
    \end{pmatrix}     
\end{equation}
\end{widetext}
Here, $\pp_\pm=\pp\pm\qq/2$, $N_{\rm eq}(E)=n_{\rm eq}(-E\sigma_z) $ is the equilibrium distribution (with $n_{\rm eq}(E)=1/(1+\eee^{E/T})$ the scalar Fermi-Dirac distribution),
\begin{equation}\label{eq:local_energy}
    \delta \epsilon_{\textbf{p}\sigma}(\qq) = \frac{1}{V} \sum_{\textbf{p}'\sigma'}f_{\sigma\sigma'}(\textbf{p},\textbf{p}')
    \langle(\hat{\gamma}^{\rm g}_{\pp_-'\sigma'})^\dagger \hat{\gamma}^{\rm g}_{\pp_+'\sigma'}\rangle
\end{equation}
is the fluctuation of the quasiparticle energy due to the Fermi liquid interaction
$f_{\sigma\sigma'}(\pp,\pp')=\mathcal{B}_{\sigma\sigma'}(\pp,\pp'|\pp',\pp)$.
and
\begin{equation}\label{eq:gap_fluctuation}
    \delta \Delta(\qq) = \frac{g_{\uparrow\downarrow}^s}{V}\sum_{\textbf{p}}\langle\hat{\gamma}^{\rm g}_{-\textbf{p}_-\downarrow}\hat{\gamma}^{\rm g}_{\textbf{p}_+\uparrow}\rangle
\end{equation}
is the fluctuation of the (gauge-invariant) gap.
The Nambu collision integral $I[N]$
is given in the End Matter.
We Fourier transform
the macroscopic fields (including the gauge fields) according to
$f(\rr)=\sum_{\qq}\eee^{\ii \qq\cdot\rr} f(\qq)$,
and Wigner transform the microscopic fields
according to
$f(\pp,\rr)=\sum_{\qq}\eee^{\ii \qq\cdot\rr} f(\pp,\qq)$. 

In the general case, the internal degrees of freedom of the Cooper
pairs are not at equilibrium, and the off-diagonal elements of $N$ 
can fluctuate independently from the normal fluid and the gauge fields. 
In this case, the kinetic equation \eqqref{eq:matrix_kinetic}
is closed by imposing that there be no
homogeneous phase fluctuations in $\delta\Delta$:
\begin{equation}\label{eq:gap_phase_fluctuation}
    \sum_\pp \text{Tr}(\sigma_y N(\pp,\qq)) =0
\end{equation}
in other words, $\delta\Delta-\delta\Delta^* = {O}(\textbf{q})$.
The kinetic equation then conserves the particle number 
$\ii\partial_t \rho=\qq\cdot \textbf{J}$ where
$\rho(\qq)=-{ (1/V)}\sum_\pp\text{Tr}(\sigma_z \hat \Gamma_{\pp_+} \hat \Gamma_{\pp_-}^\dagger)$
is the total density and $\textbf{J}(\qq)= -{ (1/V)}\sum_{\pp}(\pp/m) \text{Tr}(\hat \Gamma_{\pp_+} \hat \Gamma_{\pp_-}^\dagger)$ 
is the particle current.

\textit{Equilibrium of the condensate wavefunction}---
We now restrict to the regime where the external perturbation
does not induce an excitation of the Cooper pair wavefunction.
One can then describe the system in terms
of two coupled fluids: a superfluid whose dynamics is fully contained
in $\theta$ and a normal fluid characterized by the bogolon
density distribution 
\be\label{eq:nsigma}
n_\sigma(\pp,\qq)=\meanv{\hat b_{\pp_-\sigma}^\dagger \hat b_{\pp_+\sigma}}
\ee
This two-fluid regime is reached when
all the dynamical scales are small compared to the gap
$v_{\rm F}q,\omega,1/\tau \ll \Delta$
where the mean collision time of the normal phase $\tau\approx 1/\mathcal{A}^2 T^2$ is defined
by Eq.~(28) in \cite{devvisco} (see also the End Matter). 

The imaginary part
of $\meanv{\hat b_{\dwa} \hat b_{\upa}}$ is then negligible
\footnote{This is seen by taking the trace of \eqqref{eq:matrix_kinetic}
over $\sigma_x$: $\text{Tr}(\sigma_x(\delta \mathcal{E}(\textbf{p},\textbf{q})N_{\rm eq}(E_{\textbf{p}_-})-N_{\rm eq}(E_{\textbf{p}_+})\delta \mathcal{E}(\textbf{p},\textbf{q}))=O(q)$,
in contrast to $\text{Tr}(\sigma_y(\delta \mathcal{E}(\textbf{p},\textbf{q})N_{\rm eq}(E_{\textbf{p}_-})-N_{\rm eq}(E_{\textbf{p}_+})\delta \mathcal{E}(\textbf{p},\textbf{q}))=O(1)$.}:
\be\label{eq:sigmayN}
\text{Tr}(\sigma_y N)={O}\left(\frac{\omega}{\Delta},\frac{v_{\rm F}q}{\Delta},\frac{1}{\Delta\tau}\right)
\ee
and the real part
adiabatically follows the variations of the normal fluid and $\theta$:
\begin{multline}\label{eq:sigmaxN}
\!\!\!\!\!\!\textrm{Tr}[\sigma_xN(\textbf{p},\textbf{q})] = \frac{1-2n_{\rm eq}(E_{\textbf{p}})}{2E_{\textbf{p}}} \\ \times\Bigg[-\color{black}\frac{\Delta}{E_{\textbf{p}}}(\Dot{\theta}{+2\mu}+\delta\epsilon_{\textbf{p}\uparrow}+\delta\epsilon_{-\textbf{p}\downarrow})+\frac{2\xi_{\textbf{p}}}{E_{\textbf{p}}}\delta|\Delta|\Bigg]
\end{multline}
where $\delta|\Delta|$ is expressed below in terms of $n_{\sigma}(\pp,\qq)$.
\eqqrefs{eq:sigmayN}{eq:sigmaxN} completely determine the internal structure of the Cooper pairs
and the kinetic equation reduces to its component on the bogolon density: 
\begin{equation}\label{eq:bogolon_kinetic_equation}
    \partial_t n(\textbf{p},\rr) + \vv_{\textbf{p}}\cdot \nabla_\rr\left[ n(\textbf{p},\rr)-n_{\rm loc}(\pp,\rr)\right] = I_{\textbf{p}}[n]
\end{equation}
where $n(\pp,\qq)=n_\upa(\pp,\qq)+n_\dwa(\pp,\qq)$ and $n_{\rm loc}(\pp,\rr)=({\textrm{d}n_{\rm eq}}/{\textrm{d}E})[\delta\mathcal{E}_{11}(\pp,\rr)-\delta\mathcal{E}_{22}(-\pp,\rr)]$
is the local equilibrium bogolon density, $\vv_{\textbf{p}} = \nabla_{\textbf{p}}E_{\textbf{p}} = (\xi_{\textbf{p}}/E_{\textbf{p}})\textbf{p}/m^*$ is the group velocity, and the collision integral $I[n]$ vanishes for $n=n_{\rm loc}$. Unlike
the normal-phase collision integral, here $I[n]$ does not conserve the number of bogolons due to $1\leftrightarrow 3$ processes associated with the creation/annihilation of a Cooper pair
(see End Matter for a detailed treatment of $I[n]$).

Combining \eqqref{eq:sigmaxN} with the expression of the density fluctuations, we derive the Josephson
equation
\begin{equation}\label{eq:josephson_equation}
    -\frac{\Dot\theta}{2} = \mu +\frac{1}{\rho_0^2\chi_s}\delta\rho+\frac{1}{V}\sum_{\textbf{p}}\left.\frac{\partial E_{\textbf{p}}}{\partial \rho}\right\vert_{n} n (\textbf{p},\textbf{q})
\end{equation}
The derivatives\footnote{We drop $(\partial \Delta/\partial\mu)_{n}$ which is negligible in the BCS limit.} here are taken for a fixed bogolon distribution $n$:
\begin{equation}\label{eq:derivees_rho}
    \frac{1}{\rho^2\chi_s}\equiv\left. \frac{\partial\mu}{\partial\rho}\right\vert_{n} = \frac{1+ {\rho^2} \chi_s^0\,{F^s_0/2N_0}}{ \rho^2 \chi_s^0}, \ \left.\frac{\partial E_{\textbf{p}}}{\partial \rho}\right\vert_{n} = -\frac{1}{\rho^2 \chi_s^0}\frac{\xi_{\textbf{p}}}{E_{\textbf{p}}}
\end{equation}
The $F_l^s$ are the spin-symmetric Landau parameters, $\chi_s$ is the superfluid contribution to the compressibility, and $\rho^2 \chi_s^0 = (1/V)\sum_{\textbf{p}}(\Delta^2/E_{\textbf{p}}^3)(1-2n_{\rm eq}(E_{\textbf{p}}))$ its bare counterpart
(\textit{i.e.} for $F_0^s=0$).

Similarly, we combine the kinetic equation on $\textrm{Tr}[\sigma_xN]$ and $n(\pp,\qq)$ to rewrite the continuity equation as
\begin{equation}\label{eq:continuity_equation}
    \partial_t\rho +\nabla\cdot(\rho \vv_{\rm s}+\rho_{\rm n}(\vv_{\rm n}-\vv_{\rm s}))=0, \quad \rho_n=\rho-\rho_s
\end{equation}
where $\rho_n$ is the normal density, $\rho_{\rm n}(\vv_{\rm n}-\vv_{\rm s})=(1/V)\sum_\pp (\pp/m)n(\pp)$
is the normal current in the superfluid frame of reference.
The superfluid density $\rho_{\rm s}$ is renormalized
by the dipolar Landau coefficient $F^s_1$ \cite{Legget1965,Legget1966}:
\begin{equation}\label{eq:superfluid_fraction}
    \rho_{\rm s} = \frac{\rho^{0}_{\rm s}}{1+\frac{F^s_1}{3}{\bb{1-\frac{\rho_{\rm s}^{0}}{\rho}}}} \ ,\quad \frac{\rho^{0}_{\rm s}}{\rho} = 1+\int\textrm{d}\xi \frac{\textrm{d}n_{\rm eq}}{\textrm{d}E}
\end{equation}
Note that $\rho_{\rm s}\propto (\Delta/T)^2$ near $T_{\rm c}$, and that it approaches $\rho$ exponentially at low temperature.

When particle-hole symmetry is respected, the even and odd components of $n(\textbf{p})$ 
under reflection about the Fermi surface ($\xi_\pp\to-\xi_\pp$) are decoupled
\footnote{We note that the even components of $n$ are weighted by the factor $\Delta/E_{\textbf{p}}$ which favors quasiparticles whose energy $E_{\textbf{p}}$ is close to $\Delta$. Meanwhile the odd components are weighted by $\xi_{\textbf{p}}/E_{\textbf{p}}$ which favors more energetic quasiparticles. Thus, 
phase/density fluctuations on the one side, and amplitude fluctuations on the other are triggered
by somewhat distinct energy sectors.}.
In particular, modulus fluctuations
\begin{equation}
   \delta|\Delta| = -\frac{1}{V\rho^2\chi_s^0}\sum_{\textbf{p}}\frac{\Delta}{E_{\textbf{p}}}n(\textbf{p},\textbf{q})
\end{equation}
are decoupled from $\delta\rho$ and $\theta$.

\textit{Two fluids hydrodynamics}---
We finally consider the two-fluid hydrodynamic regime $v_{\rm F}q\tau,\omega\tau\ll 1$,
where the collision integral dominates the kinetic equation
and restores $n$ to $n_{\rm loc}$.
The only components of $n(\pp)-n_{\rm loc}$ that fluctuate significantly 
in this regime are those that are conserved by the collision integral,
that is the normal current $\rho_n(\vv_{\rm n}-\vv_{\rm s})$ and the energy density (or local
temperature) $T\delta s=\delta e {-\mu\delta\rho}= c_{\rm V}\delta T = {(1/V)} \sum_{\textbf{p}} E_{\textbf{p}}n(\textbf{p})$.
To single out these conserved quantities, we rewrite  $n(\pp)$
using the Chapman–Enskog expansion
\cite{Nozieres1969,Wolfle1990,Wolfle1978,Wolfle1977,Einzel1984}:
\begin{equation}\label{eq:hydro_ansatz}
    n(\textbf{p},\textbf{q})-n_{\rm loc}(\pp,\qq)  = \frac{\textrm{d}n_{\rm eq}}{\textrm{d}E}\left[-2E_{\textbf{p}}\frac{\delta T}{T}-2\textbf{p}\cdot\vv_{\rm n}+\Phi(\textbf{p})\right]
\end{equation}
Here, the distribution $\Phi={O}(\omega\tau)$ is orthogonal to the conserved eigenfunctions\footnote{Explicitly, $\sum_\pp { (\dd n_{\rm eq}/\dd E)} \pp \Phi(\pp)=0$ and $\sum_\pp$ $ { (\dd n_{\rm eq}/\dd E)} E_\pp$ $\Phi(\pp)=0$} of $I[n]$. 
It contains the dissipative currents that enter into the hydrodynamic equations and
its adiabatic elimination gives access to the transport coefficients.

The conserved quantities and gauge fields then obey
the two-fluid hydrodynamical system \cite{Khalatnikov1966,Shumeiko1973,Stringari2013,Liu2022}:
\begin{align}
&m \partial_t (\rho_{\rm n}v_{\rm n}+\rho_{\rm s}v_{\rm s}) +\frac{1}{\rho_0 \chi}\partial_z \rho +s\ \partial_z T =\frac{4}{3}\eta\ \partial_{z}^2v_{\rm n}\label{eq:navier_stokes}\\
 &m\partial_tv_{\rm s} +\frac{1}{\rho^2\chi}\partial_z\rho =m^2\rho_{\rm s}\zeta_{\rm s}\ \partial_{z}^2(v_{\rm s}-v_{\rm n})\label{eq:equation_vs} \\
& \partial_t s +s\partial_z v_{\rm n} = \frac{\kappa}{T} \ \partial_{z}^2 T \label{eq:heat_equation}
\end{align}
where $z$ is parallel to $\qq$, and we restricted ourselves to longitudinal flows $\vv_{\rm n}=v_{\rm n}(z)\qq/q$.
The terms of order $O(\omega\tau)^0$ in the Chapman-Enskog expansion (on the left-hand side of Eqs.~\eqref{eq:navier_stokes}--\eqref{eq:equation_vs}--\eqref{eq:heat_equation}) involve the equation of state via
the isothermal compressibility $\chi^{-1} = \rho^2 (\textrm{d}\mu/\textrm{d}\rho)_T = p_{\rm F}^2\rho (1+F_0^s)/3m^*$,
the specific heat
\footnote{Expression \eqref{eq:specific_heat} of $c_{\rm V} $ is obtained by projecting  the decomposition \eqref{eq:hydro_ansatz} of $n$ over the energy $E_\pp$ (including the modulus fluctuation $\delta|\Delta|$ contained in $n_{\rm loc}$).} 
\begin{equation}\label{eq:specific_heat}
    c_{\rm V} = s+\frac{mp_{\rm F}T}{\pi^2}\frac{\rho_{\rm n}}{\rho_{\rm s}}\left(\frac{\Delta}{T}\right)^2
\end{equation}
or the entropy density $s$ \eqref{eq:entropy}
\begin{equation}\label{eq:entropy}
    s = -\frac{3}{\pi^2}c_{\rm n} \int^{+\infty}_{-\infty}\textrm{d}\xi \ \frac{\textrm{d}n_{\rm eq}}{\textrm{d}E} \left(\frac{\xi}{T}\right)^2
\end{equation}
where $c_n=m^\ast \pF T/3$ is the specific heat of the normal phase. 
In the weak-coupling limit,
we neglect $(\partial s/\partial \rho)_T$. 
One can also recognize
the pressure gradient in the Navier-Stokes momentum \eqqref{eq:navier_stokes} using
the Gibbs-Duhem relation. 
 
The dissipative terms on the right-hand side of Eqs.~\eqref{eq:navier_stokes}--\eqref{eq:equation_vs}--\eqref{eq:heat_equation}
are of order $O(\omega\tau)$. We obtain the three transport coefficients that control
them, $\eta$, $\zeta_{\rm s}$ and $\kappa$, through an exact inversion of the collision kernel in an orthogonal basis of functions. Alongside the basis of Legendre
polynomials for the angular dependence, we construct in the End Matter families of orthogonal polynomials for the energy dependence.
These bases recovers the variational approximation \cite{Wolfle1990} upon truncation to their first element,
and rapidly converges to the exact result upon increasing the dimension.
We obtain:
\begin{align}
&\frac{\eta}{\rho} = \frac{1}{5}\frac{p_{\rm F}^2\tau_{\eta}}{m^*}  \label{eq:eta}\\
&m^2\rho \zeta_{\rm s} = \frac{1}{3}\frac{p_{\rm F}^2\tau_{\zeta}}{m^*}\label{eq:zeta}\\
& \kappa = \frac{1}{3}c_{\rm n}v_{\rm F}^2 \tau_{\kappa}\label{eq:kappa}
\end{align}
where the collision times $\tau_\eta$, $\tau_\zeta$ and $\tau_\kappa$ are calculated
in the End Matter.
     
\begin{figure}
    \includegraphics[width=0.45\textwidth]{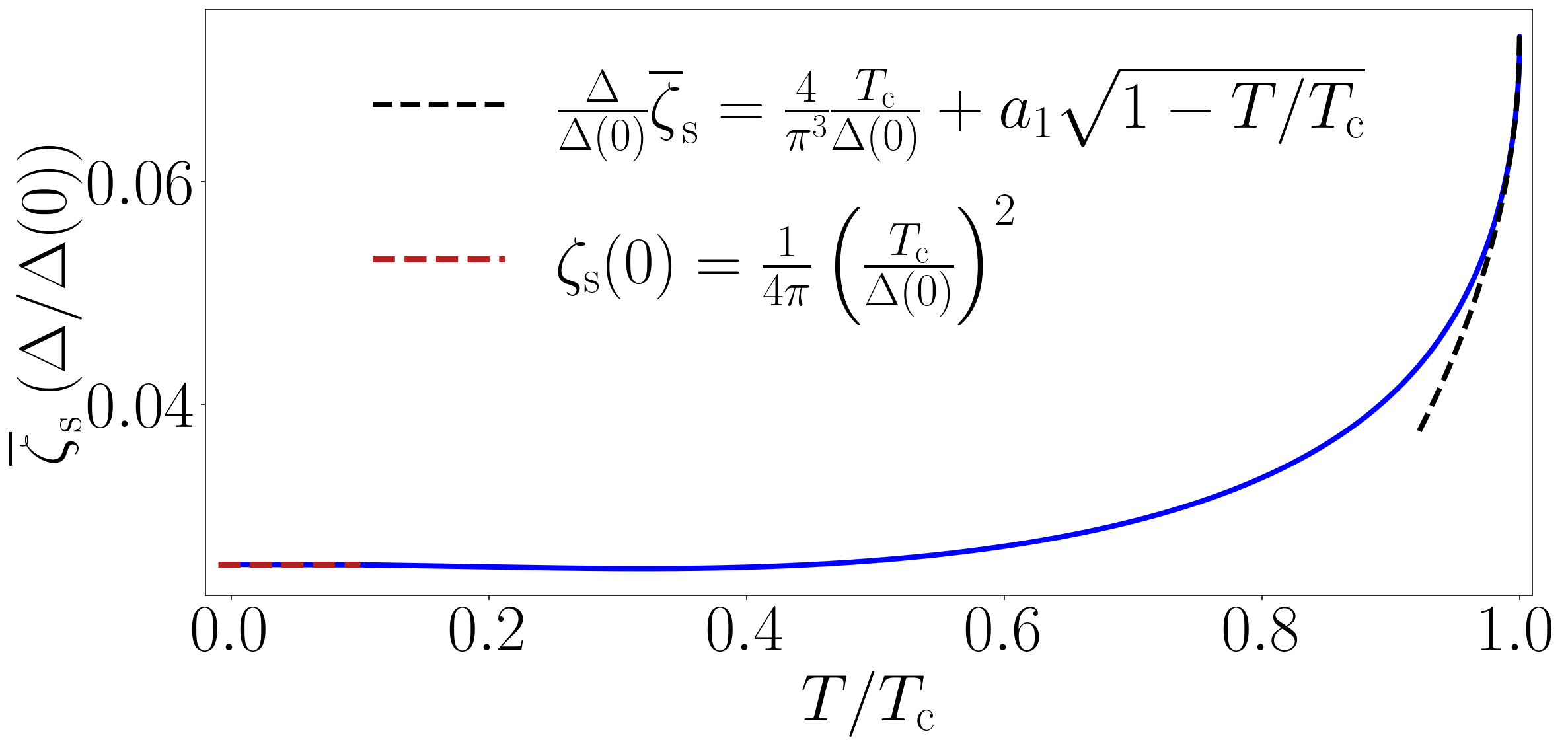}
    \caption{Dimensionless phase viscosity $\overline{\zeta}_s = \frac{2m^2N_0}{\tau(T_{\rm c})} \zeta_s$ multiplied by $\Delta/\Delta(0)$ and shown versus $T/T_{\rm c}$ (blue curve). With the collision amplitudes computed to second order in $k_{\rm F}a$, $\zeta_s$ is directly proportional to $\tau(T_c)$ such that $\bar\zeta_s$ is independent of $k_{\rm F}a$. 
    At the superfluid transition $\overline{\zeta}_{\rm s}$ diverges as $(4/\pi^3)(T_c/\Delta)+O(1)$, 
    which gives the square-root depart in $\overline{\zeta}_{\rm s}(\Delta/\Delta(0))$ (black-dashed curve, with $a_1=-0.178$ obtained by fitting). 
    The finite nonzero limit of $\overline{\zeta}_{\rm s}$ when $T\to0$ is shown as a red-dashed line.
    We truncated the collision matrix \eqref{eq:mat_coll_proj} at $n_{\rm max}=38$ to compute the transport coefficients.
    \label{fig:zeta}}
\end{figure}
\begin{figure}
    \includegraphics[width=0.45\textwidth]{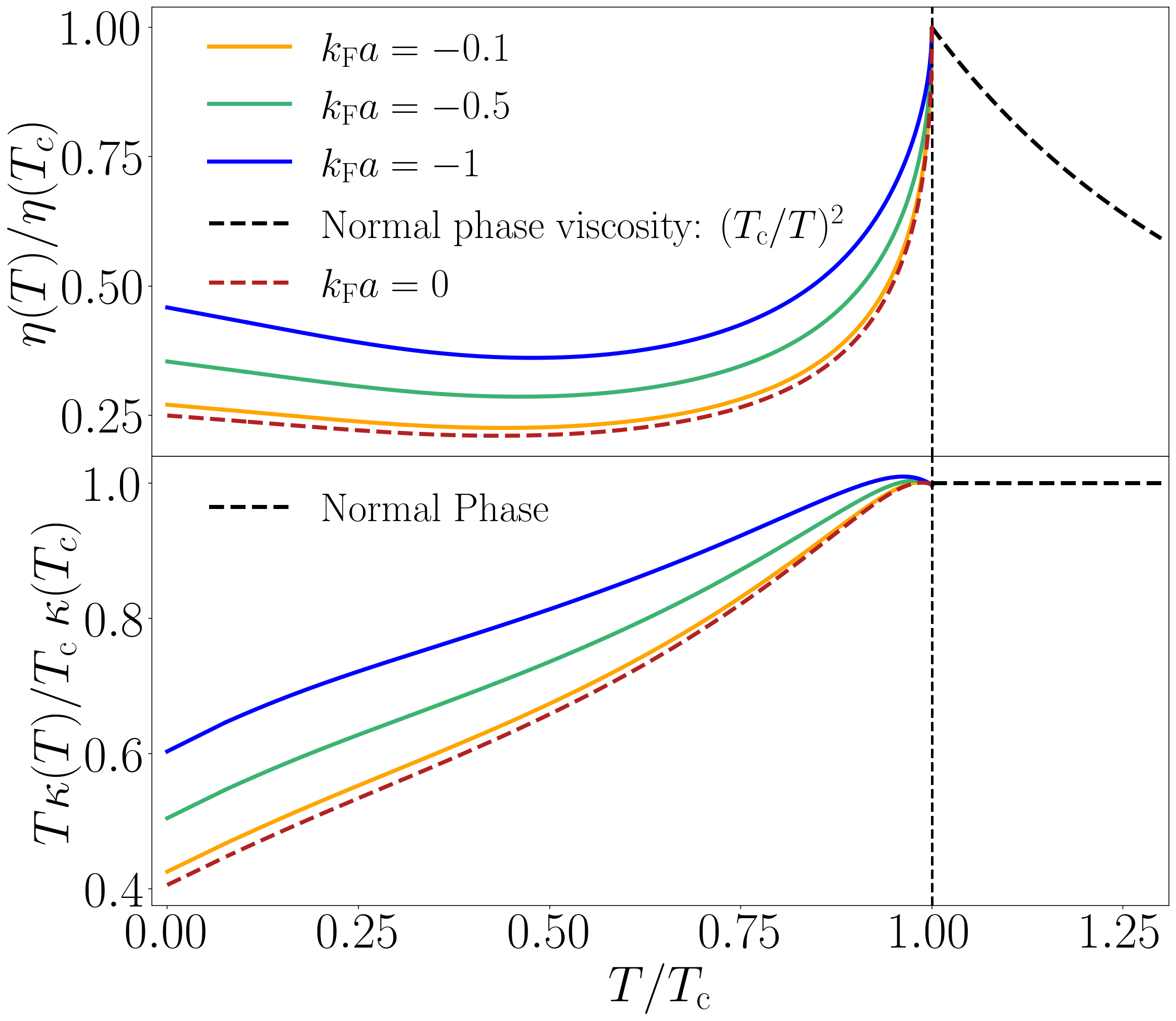}
    \caption{(Top panel) Reduced shear viscosity $\eta(T)/\eta(T_{\rm c})$ versus $T/T_{\rm c}$ for different interaction strengths $k_{\rm F}a$. At the superfluid transition, the $1/T^2$ Fermi-liquid behavior of $\eta$ (black-dashed) turns into a square-root decay \cite{Smith2005b} $\eta(T)/\eta(T_{\rm c})-1 \propto \sqrt{1-T/T_{\rm c}}$ with an analytically-computable prefactor \cite{Wolfle1978}.
    The viscosity then exhibits a minimum whose position and magnitude depend on the interaction strength, and remains finite and nonzero when $T\to 0$. (Bottom panel) The reduced thermal conductivity $T\kappa(T)/T_{\rm c}\kappa(T_{\rm c})$ departs linearly at $T_{\rm c}$, passes through a maximum at intermediate temperatures, and has a finite nonzero $T\to0$ limit.}
    \label{fig:eta}
\end{figure}

Near $T_{\rm c}$, $\eta$ and $\kappa$, which already exist in the normal phase, 
remain continuous but exhibit cusps, while $\zeta_{\rm s}$ diverges as $1/\Delta$. 
This divergence reflects the slowdown of bogolon population relaxation.
Our results require $\Delta\tau\gg1$ 
\cite{Wolfle1977}, which, at weak coupling, excludes a narrow region $|1-T/T_{\rm c}|\lesssim(\kF a)^4(T_{\rm c}/\TF)^2$. 
Our results also exclude the critical regime, where the behavior of $\zeta_{\rm s}$ is governed by dynamic critical scaling. 
At weak coupling, however, the critical region is even narrower \cite{Dupuis2016}.

At low temperature ($T\ll T_c$), $\eta$, $\zeta_s$ and $\kappa T$ converge
to finite nonzero limits that can be computed analytically,
owing to the exactness of the variational approximation.
Note however that those transport coefficients
act on an exponentially suppressed bogolon population,
such that the diffusivities $\kappa/c_{\rm V}$ and $\eta/m\rho_{\rm n}$
diverge exponentially.
Besides, 
the contribution of phononic
excitations to the normal fluid (omitted here)
can no longer be neglected at low temperature, even at weak coupling.
In particular, phonon-bogolon collisions convert
the exponential divergence of the bogolon lifetime $\propto \eee^{\Delta/T}$
to a power-law divergence $\propto 1/T^7$ \cite{amorbf}.

Our combined results predict the attenuation of second sound.
At weak coupling, or when $T\to T_{\rm c}$, the two-fluid
system describes a first sound identical to that 
of the normal phase ($mc_1^2=1/\rho \chi$)
and a second sound with a velocity\footnote{In the
weak-coupling limit, we neglect $(c_p-c_V)/c_V=O(T^2)$.}
\begin{equation}\label{eq:second_sound}
    m c_2^2 =\frac{s^2T}{\rho c_{\rm p}} \frac{\rho_{\rm s}}{\rho_{\rm n}}
\end{equation}
small compared to $\vF$. In this case, its attenuation
is given by an analogue of the Stokes–Kirchhoff law
\begin{equation}\label{eq:damping}
    \gamma_2 = \frac{\kappa}{c_{\rm V}}+\frac{1}{m\rho}\frac{\rho_{\rm s}}{\rho_{\rm n}}\left(\frac{4}{3}\eta+\rho^2m^2\zeta_{\rm s}\right)
\end{equation}
where the complex frequency of the wave is $z_2=c_2 q -\ii \gamma_2 q^2/2$.

\begin{figure}[htb]
    \includegraphics[width=0.45\textwidth]{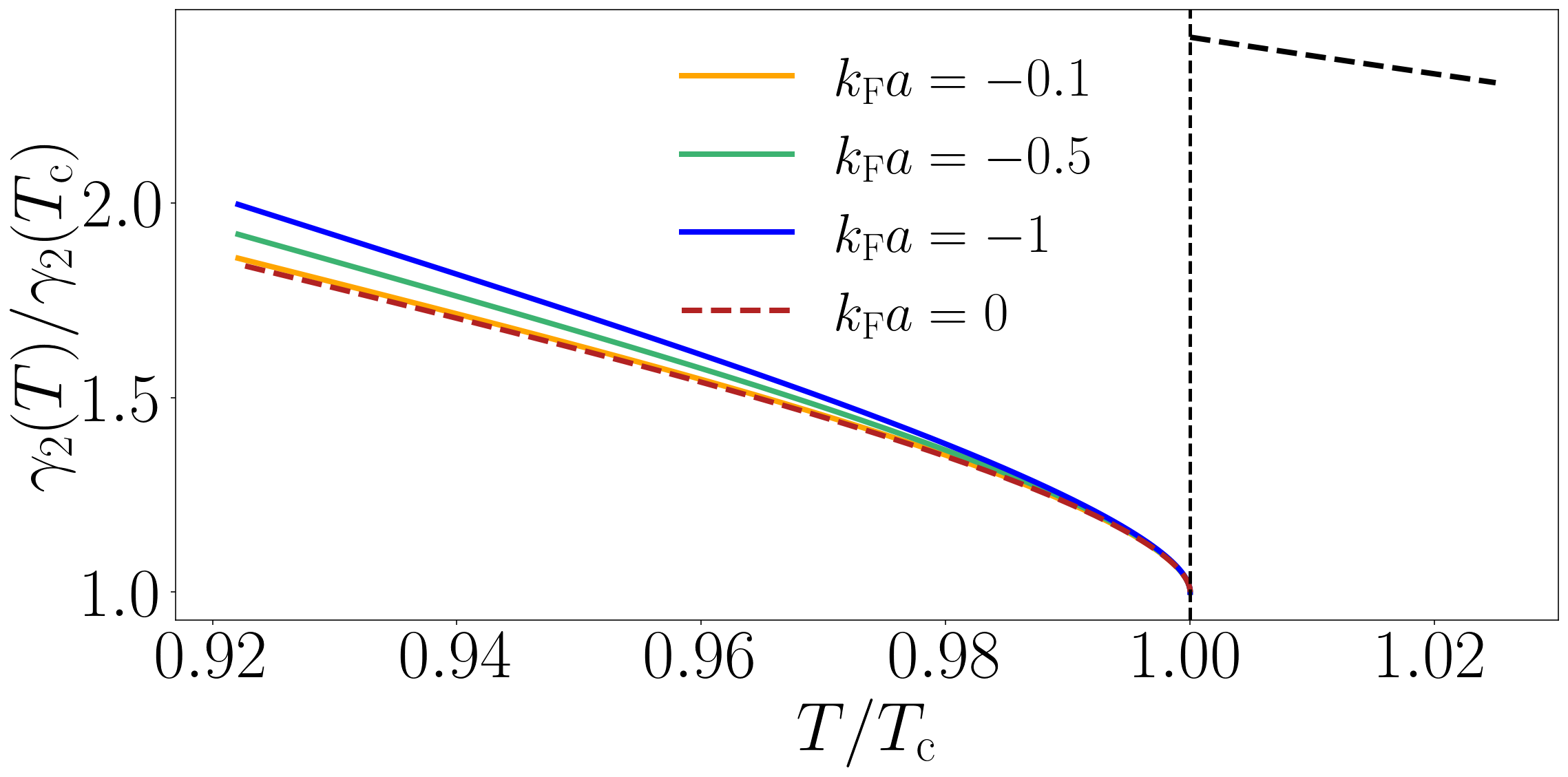}
    \caption{Reduced second sound attenuation $\gamma_2(T)/\gamma_2(T_{\rm c})$ as a function of $T/T_{\rm c}$ for different interaction strenghts $k_{\rm F}a$. The plot is zoomed about $T_c$ to highlight the $\sqrt{1-T/T_{\rm c}}$ upward depart. The exponential divergence of $\gamma_2$ as $T\rightarrow 0$ has little experimental relevance and is not shown here. Note the discontinuity between $\gamma_2(T_{\rm c})=\kappa(T_{\rm c})/c_V(T_{\rm c}^-)$ and the thermal diffusivity $\kappa(T_{\rm c})/c_n(T_{\rm c}^+)$ of the normal phase (black dashed curve) due to the jump of the specific heat $c_{\rm V}(T_{\rm c}^-)/c_{\rm n}(T_{\rm c}^+) = 1+12/(7\zeta(3))\simeq 2.43$.}
    \label{fig:amortissement}
\end{figure}
Fig.~\ref{fig:amortissement} shows the square-root increase
of $\gamma_2$ as $T$ is lowered from $T_c$.

\textit{Conclusion---} 
We have described the dissipative terms of two-fluid hydrodynamics using 
a microscopic description of the normal fluid in terms of fermionic Bogoliubov
quasiparticles, which is valid on the BCS side of the BEC-BCS crossover, away from the low temperature regime.
We noticed in particular a divergence of the phase viscosity $\zeta_s$ associated with the critical slowdown of 
the quasiparticle-number relaxation rate. Combined with the existing studies
of the phonon kinetics \cite{Schafer2007,Manuel2009,Tsimokha2026}, our study paves the way
to a more general approach accounting for both the fermionic and phononic
components of the normal fluid. Such approach would describe not only ultracold gases but also to neutron matter \cite{Pethick2013,Clark2019}.

Although we have focused here on the hydrodynamic limit, where
the condensate remains in local equilibrium, our kinetic equation of the Nambu spinor
is more general, and may capture the formation or destruction of the pair condensate
following, for example, a dynamical phase transition \cite{Vale2021}.

\begin{acknowledgements}
H.K. acknowledges support from the French Agence Nationale de la Recherche (ANR), under grant ANR-23-ERCS-0005 (project DYFERCO)
\end{acknowledgements}

\bibliography{biblio_deuxfluides.bib}
\appendix
\subsection{End matter}

\section{Bogolon collision integral}
We explain in this section how to decompose and invert the linearized collision integral
and deduce the collision times $\tau_\eta$, $\tau_\zeta$ and $\tau_\kappa$ introduced in the main text.

\textit{Collision integral---}As usual in kinetic theory, we compute $I[N]$ in a homogeneous system
(that is for $q=0$):
\begin{widetext}
\be
\partial_t \meanv{\hat B_\pp \hat B_\pp^\dagger(t)}\big\vert_{\rm coll} = I_\pp[N]=-\int_{-\infty}^0 \dd t' \eee^{\eta t'} \meanvlr{\bbcro{\bbcro{\hat B_\pp \hat B_\pp^\dagger, \hat V(t)},\hat V(t+t')}}
\ee
where $\hat V$ is the quartic part of $\hat H_{\rm eff}^{\rm g}$ in \eqqref{eq:H}. Treating the right-hand side in the Born-Markov approximation,
{combining $I_{\textbf{p}}[n]=-(I_{\textbf{p}}[N])_{11}+(I_{-\textbf{p}}[N])_{22}$} to form the collision integral of the bogolon density $n(\pp)$, we have
\begin{equation}\label{Icoll}
\begin{split}
    \partial_t n(\pp)=I_{\textbf{p}}[n] & = \frac{2\pi}{T{V^2}}\sum_{\substack{\textbf{p}_b,\textbf{p}_c,\textbf{p}_d\\ \sigma_b,\sigma_c,\sigma_d=\pm1}} \mathcal{W}_{+,{\sigma_b|\sigma_c,\sigma_d}}(\textbf{p},\textbf{p}_b|\textbf{p}_c,\textbf{p}_d) \ \delta\left(E_{\textbf{p}}+\overline{E}_{\textbf{p}_b}-\overline{E}_{\textbf{p}_c}-\overline{E}_{\textbf{p}_d}\right)\\
    &\times \bbcro{1-n_{\rm eq}(E_{\textbf{p}})}\bbcro{1-n_{\rm eq}(\overline{E}_{\textbf{p}_b})}n_{\rm eq}( \overline{E}_{\textbf{p}_c})n_{\rm eq}(\overline{E}_{\textbf{p}_d})\left[\Phi({\textbf{p}})+\sigma_b\Phi({\sigma_b\textbf{p}_b})-\sigma_c\Phi({\sigma_c\textbf{p}_c})-\sigma_d\Phi({\sigma_d\textbf{p}_d})\right]
\end{split}
\end{equation}
where $\bar E_{\pp_i}=\sigma_i E_{\pp_i}$ and we have used the change of variable $n\to \Phi$ (\eqqref{eq:hydro_ansatz}). The bogolon collision probability
    \begin{equation}
    \begin{split}
        \mathcal{W}_{\sigma_1,\sigma_2|\sigma_3,\sigma_4}(\textbf{p}_1,\textbf{p}_2|\textbf{p}_3,\textbf{p}_4) & = \frac{1}{8}\left(1+\frac{\Delta^4+\xi_{\grp_1}\xi_{\grp_2}\xi_{\grp_3}\xi_{\grp_4}}{\Eb_{\grp_1}\Eb_{\grp_2}\Eb_{\grp_3}\Eb_{\grp_4}}+\sum_{\substack{i=1\\i>j}}^4\frac{\xi_{\grp_i}\xi_{\grp_j}}{\Eb_{\grp_i}\Eb_{\grp_j}}\right) W(\grp_1,\grp_2|\grp_3,\grp_4) \ \delta_{\grp_1+\grp_2}^{\grp_3+\grp_4} \\
        &+ \frac{\Delta^2}{8}\left[\frac{1}{\Eb_{\grp_2}\Eb_{\grp_4}}\left(1+\frac{\xi_{\grp_1}\xi_{\grp_3}}{\Eb_{\grp_1}\Eb_{\grp_3}}\right)+\frac{1}{\Eb_{\grp_1}\Eb_{\grp_3}}\left(1+\frac{\xi_{\grp_2}\xi_{\grp_4}}{\Eb_{\grp_2}\Eb_{\grp_4}}\right)\right]W_{\beta}(\grp_1,\grp_2|\grp_3,\grp_4)\delta_{\grp_1+\grp_2}^{\grp_3+\grp_4}
    \end{split}
\end{equation}
\end{widetext}
is expressed in terms of the normal phase collision amplitudes \cite{Eliashberg1972,Wolfle1990} $\mathcal{A}_{\uparrow\downarrow}=\mathcal{B}_{\uparrow\downarrow}$
and $\mathcal{A}_{\uparrow\uparrow}(\grp_1,\grp_2|\grp_3,\grp_4)=\mathcal{B}_{\uparrow\uparrow}(\grp_1,\grp_2|\grp_3,\grp_4)-\mathcal{B}_{\uparrow\uparrow}(\grp_1,\grp_2|\grp_4,\grp_3)$.
In \eqqref{Icoll}
\begin{multline}
    W = \frac{1}{2}|\mathcal{A}_{\uparrow\uparrow}(\textbf{p},\textbf{p}_2|\textbf{p}_3,\textbf{p}_4)|^2\\
    +\frac{1}{2}\left(|\mathcal{A}_{\uparrow\downarrow}(\textbf{p},\textbf{p}_2|\textbf{p}_3,\textbf{p}_4)|^2+|\mathcal{A}_{\uparrow\downarrow}(\textbf{p},\textbf{p}_2|\textbf{p}_4,\textbf{p}_3)|^2\right)
\end{multline}
is the spin-symmetric collision probability of the normal phase, and
\begin{multline}
    W_{\beta} = \mathcal{A}_{\uparrow\downarrow}(\grp,\grp_2|\grp_3,\grp_4)\mathcal{A}_{\uparrow\downarrow}(\grp,-\grp_4|\grp_3,-\grp_2) \\
    +2\mathcal{A}_{\uparrow\uparrow}(\grp,\grp_2|\grp_3,\grp_4)\mathcal{A}_{\uparrow\downarrow}(\grp,-\grp_4|-\grp_2,\grp_3)
\end{multline}
is specific to the superfluid phase \cite{Wolfle1990}.
Note that the amplitude $\mathcal{A}_{\upa\upa}$ drops out of $W$ when restricting to second order in $\kF a$ (as it is the case in the normal phase)
but not of $W_{\beta}$.

\textit{Angular decomposition of the kinetic equation---}We are now in position to decompose the kinetic equation. We first expand over spherical harmonics
using
\begin{equation}
    n(\textbf{p},\textbf{q})  =  \frac{\textrm{d}n_{\rm eq}}{\textrm{d}E}\sum_l \nu^l(y) P_l(u), \quad \Phi(\pp,\qq)=\sum_l \Phi^l(y) P_l(u) 
\end{equation}
where $u=\cos(\hat \pp,\hat \qq)$, $y=\xi_\pp/T$ and $P_l$ are the Legendre polynomials. {We restrict to distributions $\Phi^l(y)$ that are
odd in energy $\Phi^l(-y)=-\Phi^l(y)$, which is sufficient to compute the transport coefficients.} \eqqref{eq:bogolon_kinetic_equation} projected over $P_l$ reads\footnote{
We give the angular projection of the collision integral \eqqref{Icoll}:
\be
\int \dd u\frac{P_l(u)}{\lVert P_l\rVert^2} \frac{I_{\pp}[n]}{\dd n_{\rm eq}/\dd E}=-\frac{1}{\tau}\int \dd y' \mathcal{M}^l(y,y') \Phi_l(y')
\ee}
\begin{widetext}
    \begin{equation}
        \frac{\ii}{\vF q}\partial_t \nu^l -\frac{y}{e}\left[\frac{l+1}{2l+3}\Phi^{l+1}+\frac{l}{2l-1}\Phi^{l-1}\right]+2y\delta T\delta_{l,1}+\frac{2}{3}\frac{y}{e}p_{\rm F}v_{\rm n}\left(\delta_{l,0}+2\delta_{l,2}\right) = -\frac{\ii}{\vF q \tau}\int \textrm{d}y'\mathcal{M}^l(y,y')\Phi^l(y')
    \end{equation}
where we have written the projected collision integral in terms of a collision kernel:
\begin{equation}
    \mathcal{M}^l(y,y') = \delta(y-y')\left(\Gamma^{\alpha}(y)+(\beta_0/2)\Gamma^{\beta}(y)\right)-\frac{yy'}{ee'}\bb{\alpha_l E_l^{\alpha}(y,y'){-}\beta_lE^{\beta}_l(y,y')}
\end{equation}
\end{widetext}
We work from then on in temperature units with $\delta=\Delta/T$ the dimensionless gap,
$e=\sqrt{y^2+\delta^2}$ the dimensionless BCS dispersion relation, and the same relation
between $y'$, $y_3$, $y_4$ and $e'$, $e_3$, $e_4$.
As in the normal phase, we manage to factorize
the angular and energy dependences. The angular
part is set by the averages of the collision probability
\begin{equation}\label{alphal}
    \alpha_l = \frac{2}{2l+1}\frac{2\Omega_{\rm S}^l-(-1)^l\Omega_{\rm E}^l}{\Omega_{\rm E}^0}
\end{equation}
where $\Omega_E^l$ and $\Omega_S^l$ are related to $W$ by Eqs.~(A21)--(A22) in \cite{devvisco}, and\footnote{In \eqqref{betal}, the angle $\theta$
is taken between $\pp_1$ and $\pp_3$, and $\phi$ between $\pp_1+\pp_3$ and $\pp_2+\pp_4$.}
\begin{equation}\label{betal}
    \beta_l = {\frac{2}{\Omega_{\rm E}^0}}\left\langle\frac{W_{\beta}(\grp_1,\grp_2|\grp_3,\grp_4)}{2\sin{\frac{\theta}{2}}}P_l(\cos{\theta})\right\rangle_{\theta,\phi}
\end{equation} 
is a parameter specific to the {superfluid} phase.

The energy part contains two reduced quasiparticle rates on the diagonal
\begin{equation}
    \Gamma^{a}(y) = 2\sum_{\sigma'}\int^{+\infty}_{-\infty}\textrm{d}y' E_{\sigma'}^{\Gamma_{a}}(y,y')
\end{equation}
($a=\alpha$ or $\beta$) and two off-diagonal kernels
\begin{equation}
    E_l^a = (-1)^lE_+^a+E_-^a
\end{equation}
This makes a total of 4 energy kernels
\begin{widetext}
\begin{equation}
    \begin{split}
    \begin{pmatrix}
    E^{\alpha}_{\sigma'}(y,y')\\
    E^{\beta}_{\sigma'}(y,y') \\
    E^{\Gamma_\alpha}_{\sigma'}(y,y') \\
    E^{\Gamma_\beta}_{\sigma'}(y,y') 
    \end{pmatrix} &= \frac{1}{8}\sum_{\sigma_3,\sigma_4}\int^{+\infty}_{-\infty}\textrm{d}y_3\textrm{d}y_4 \ \delta(e+\overline{e}'-\overline{e}_3-\overline{e}_4)     \begin{pmatrix} 1 \\     \frac{\delta^2}{\overline{e}_3\overline{e}_4} \\ {1+\frac{\delta^4}{e \overline{e}' \overline{e}_3 \overline{e}_4}} \\ \frac{1}{2}\bb{\frac{\delta^2}{e  \overline{e}_3}+\frac{\delta^2}{ \overline{e}' \overline{e}_4}+3\leftrightarrow 4} \end{pmatrix}\\
      &\times \left[\vphantom{\frac{1}{2}}n_{\rm eq}(\overline{e}')\bbcro{1-n_{\rm eq}(\overline{e}_3)}\bbcro{1-n_{\rm eq}(\overline{e}_4)}+\bbcro{1-n_{\rm eq}(\overline{e}')}n_{\rm eq}(\overline{e}_3)n_{\rm eq}(\overline{e}_4)\right]
    \end{split}
\end{equation}
where $\overline{e}'=\sigma' e'$ and similarly for $\bar e_3$ and $\bar e_4$.

\end{widetext}
\textit{Energy decomposition---}
{To decompose the energy kernels, we introduce distinct scalar products
for the even and odd $l$
\begin{align}
    \langle f|h\rangle_{\rm even} &= \int^{+\infty}_{-\infty}\textrm{d}y\ \frac{y^2}{e^2}g(e)f(y)h(y)\\
    \langle f|h\rangle_{\rm odd} &= \int^{+\infty}_{-\infty}\textrm{d}y\ g(e)f(y)h(y)
\end{align}
where $g(e)=n_{\rm eq}(e)[1-n_{\rm eq}(e)]=1/4\text{cosh}^2(e/2)$. The orthogonal polynomials are defined by
  $\langle Q_n|Q_m \rangle= \delta_{nm} \lVert Q_n \rVert^2$ with $Q_0=1$ and $Q_1=y$ both in the even and odd case.
We then project the distribution $\Phi$ and the kernel $\mathcal{M}$ 
in two different ways
\begin{equation}
\Phi^l(y)=
\begin{cases}
\frac{y}{e}\sum_{\substack{n=0\\ n \text{ even}}}^{+\infty} \Phi_n^l Q_n^{\rm even}(y),\, &l \text{ even} \\ 
\sum_{\substack{n=1\\ n \text{ odd}}}^{+\infty} \Phi_n^l Q_n^{\rm odd}(y),\, &l \text{ odd}
\end{cases}
\end{equation}
\be\label{eq:mat_coll_proj}
\mathcal{M}_{nn'}^l\!\!=\!\!\int_{-\infty}^{\infty}\!\!\!\!\!\! {{g(e)} \dd y\dd y'}\mathcal{M}^l(y,y') \!
\begin{cases} 
\frac{Q_n^{\rm even}(y) Q_{n'}^{\rm even}(y')}{||Q_n^{\rm even}||^2}\frac{yy'}{ee'},\, l \text{ even} \\ 
\frac{Q_n^{\rm odd}(y) Q_{n'}^{\rm odd}(y')}{||Q_n^{\rm odd}||^2}, \, l \text{ odd}
\end{cases}
\end{equation}
The dissipative currents that enter the Navier-Stokes equations
coincide with single components of the function $\Phi$:
its $\Phi^{l=2}_{n=0}$ component corresponds to the shear stress that relaxes $\vv_{\rm n}$, $\Phi_0^0$ corresponds to the phase current
that relaxes gradients of $\vv_{\rm s}-\vv_{\rm n}$ and $\Phi_1^1$ is the heat current that relaxes $\delta s$.
The adiabatic elimination of the dissipative currents
is achieved by inverting the matrices $\mathcal{M}^l$ for $l=0,1$ and $2$,
yielding the collision times:
\begin{align}
    \frac{\tau_{\eta}}{\tau} &= \lVert Q_0^{\rm even} \rVert^2 \bb{\frac{1}{{\mathcal{M}}^2}}_{00} \\
    \frac{\tau_{\zeta}}{\tau} &= \lVert Q_0^{\rm even} \rVert^2 \bb{\frac{1}{{\mathcal{M}}^0}}_{00}\\
    \frac{\tau_{\kappa}}{\tau} &=  \frac{{3}\lVert Q_1^{\rm odd}\rVert^2}{\pi^2} \bb{\frac{1}{\mathcal{M}^1}}_{11}
\end{align}}

\end{document}